\documentclass[twocolumn]{aastex702}
\submitjournal{ApJL}

\usepackage{comment}
\usepackage{amsmath}

\begin{document}

\title{Rotation Agreement of the Nested Jet and Wind with the Th 28 Disk Revealed by VLT/ERIS}

\shorttitle{Jet, Wind, and Disk Rotation in Th 28}
\shortauthors{Armeni et al.}


\author[orcid=0000-0002-8533-168X]{A. Armeni}
\affiliation{INAF - Osservatorio Astronomico di Capodimonte, Salita Moiariello 16, 80131 Naples, Italy}
\email[show]{antonio.armeni@inaf.it}

\author[orcid=0000-0001-8876-6614]{A. Caratti o Garatti}
\affiliation{INAF - Osservatorio Astronomico di Capodimonte, Salita Moiariello 16, 80131 Naples, Italy}
\email[]{alessio.caratti@inaf.it}

\author[orcid=0000-0001-5776-9476]{F. Bacciotti}
\affiliation{INAF - Osservatorio Astrofisico di Arcetri, Largo E. Fermi 5, 50125 Firenze, Italy}
\email[]{francesca.bacciotti@inaf.it}

\author[orcid=0000-0002-2210-202X]{D. Coffey}
\affiliation{University College Dublin, School of Physics, Belfield, Dublin 4, Ireland}
\affiliation{Dublin Institute for Advanced Studies, School of Cosmic Physics, 31 Fitzwilliam Place, Dublin 2, Ireland}
\email[]{deirdre.coffey@ucd.ie}

\author[orcid=0000-0001-8657-095X]{J. M. Alcal\'a}
\affiliation{INAF - Osservatorio Astronomico di Capodimonte, Salita Moiariello 16, 80131 Naples, Italy}
\email[]{juan.alcala@inaf.it}

\author[orcid=0000-0002-6136-5578]{S. A. Federman}
\affiliation{INAF - Osservatorio Astronomico di Capodimonte, Salita Moiariello 16, 80131 Naples, Italy}
\email[]{samuel.federman@inaf.it}

\author[orcid=0000-0002-0474-0896]{A. Frasca}
\affiliation{INAF - Osservatorio Astrofisico di Catania, Via Santa Sofia 78, 95123 Catania, Italy}
\email[]{antonio.frasca@inaf.it}

\author[orcid=0000-0002-7035-8513]{T. Giannini}
\affiliation{INAF - Osservatorio Astronomico di Roma, Via Frascati 33, 00078 Monte Porzio Catone, Italy}
\email[]{teresa.giannini@inaf.it}

\author[orcid=0000-0002-3010-2310]{M. G. Guarcello}
\affiliation{INAF - Osservatorio Astronomico di Palermo,
Piazza del Parlamento 1, 90134 Palermo, Italy}
\email[]{mario.guarcello@inaf.it}

\author[orcid=0000-0002-9190-0113]{B. Nisini}
\affiliation{INAF - Osservatorio Astronomico di Roma, Via Frascati 33, 00078 Monte Porzio Catone, Italy}
\email[]{brunella.nisini@inaf.it}

\author[orcid=0000-0003-2733-5372]{L. Podio}
\affiliation{INAF - Osservatorio Astrofisico di Arcetri, Largo E. Fermi 5, 50125 Firenze, Italy}
\email[]{linda.podio@inaf.it}

\author[orcid=0000-0003-0204-8190]{C. Zanni}
\affiliation{INAF - Osservatorio Astrofisico di Torino,
Via Osservatorio 20, 10025 Pino Torinese, Italy}
\email[]{claudio.zanni@inaf.it}

\author[orcid=0000-0002-6382-2613]{G. Agapito}
\affiliation{INAF - Osservatorio Astrofisico di Arcetri, Largo E. Fermi 5, 50125 Firenze, Italy}
\email[]{guido.agapito@inaf.it}

\author{A. Agudo Berbel}
\affiliation{Max-Planck-Institut f\"ur extraterrestrische Physik, Giessenbachstrasse 1, 85748 Garching, Germany}
\email[]{agudo@mpe.mpg.de}

\author[orcid=0000-0002-4236-2339]{M. Bonaglia}
\affiliation{INAF - Osservatorio Astrofisico di Arcetri, Largo E. Fermi 5, 50125 Firenze, Italy}
\email[]{marco.bonaglia@inaf.it}

\author[orcid=0000-0001-5301-1326]{Y. Cao}
\affiliation{Max-Planck-Institut f\"ur extraterrestrische Physik, Giessenbachstrasse 1, 85748 Garching, Germany}
\email[]{ycao@mpe.mpg.de}

\author[orcid=0000-0002-5281-1417]{G. Cresci}
\affiliation{INAF - Osservatorio Astrofisico di Arcetri, Largo E. Fermi 5, 50125 Firenze, Italy}
\email[]{giovanni.cresci@inaf.it}

\author[orcid=0000-0003-4949-7217]{R. I. Davies}
\affiliation{Max-Planck-Institut f\"ur extraterrestrische Physik, Giessenbachstrasse 1, 85748 Garching, Germany}
\email[]{davies@mpe.mpg.de}

\author{M. Deysenroth}
\affiliation{Max-Planck-Institut f\"ur extraterrestrische Physik, Giessenbachstrasse 1, 85748 Garching, Germany}
\email[]{m.deysenroth@mpe.mpg.de}

\author{F. Eisenhauer}
\affiliation{Max-Planck-Institut f\"ur extraterrestrische Physik, Giessenbachstrasse 1, 85748 Garching, Germany}
\email[]{eisenhau@mpe.mpg.de}

\author[orcid=0009-0000-2559-3381]{H. Feuchtgruber}
\affiliation{Max-Planck-Institut f\"ur extraterrestrische Physik, Giessenbachstrasse 1, 85748 Garching, Germany}
\email[]{fgb@mpe.mpg.de}

\author[orcid=0000-0003-4264-3381]{N. M. F\"orster Schreiber}
\affiliation{Max-Planck-Institut f\"ur extraterrestrische Physik, Giessenbachstrasse 1, 85748 Garching, Germany}
\email[]{forster@mpe.mpg.de}

\author[orcid=0000-0002-2767-9653]{R. Genzel}
\affiliation{Max-Planck-Institut f\"ur extraterrestrische Physik, Giessenbachstrasse 1, 85748 Garching, Germany}
\email[]{genzel@mpe.mpg.de}

\author[orcid=0000-0002-5708-0481]{S. Gillessen}
\affiliation{Max-Planck-Institut f\"ur extraterrestrische Physik, Giessenbachstrasse 1, 85748 Garching, Germany}
\email[]{ste@mpe.mpg.de}

\author{M. Hartl}
\affiliation{Max-Planck-Institut f\"ur extraterrestrische Physik, Giessenbachstrasse 1, 85748 Garching, Germany}
\email[]{hartl@mpe.mpg.de}

\author[orcid=0000-0003-4484-9295]{K. Kravchenko}
\affiliation{Max-Planck-Institut f\"ur extraterrestrische Physik, Giessenbachstrasse 1, 85748 Garching, Germany}
\email[]{kkravchenko@mpe.mpg.de}

\author[orcid=0000-0003-0291-9582]{D. Lutz}
\affiliation{Max-Planck-Institut f\"ur extraterrestrische Physik, Giessenbachstrasse 1, 85748 Garching, Germany}
\email[]{dlutz@mpe.mpg.de}

\author[orcid=0000-0003-1572-0396]{T. Ott}
\affiliation{Max-Planck-Institut f\"ur extraterrestrische Physik, Giessenbachstrasse 1, 85748 Garching, Germany}
\email[]{ott@mpe.mpg.de}

\author{S. Rabien}
\affiliation{Max-Planck-Institut f\"ur extraterrestrische Physik, Giessenbachstrasse 1, 85748 Garching, Germany}
\email[]{srabien@mpe.mpg.de}

\author{C. Rau}
\affiliation{Max-Planck-Institut f\"ur extraterrestrische Physik, Giessenbachstrasse 1, 85748 Garching, Germany}
\email[]{rau@mpe.mpg.de}

\author[orcid=0000-0002-2125-4670]{T. Shimizu}
\affiliation{Max-Planck-Institut f\"ur extraterrestrische Physik, Giessenbachstrasse 1, 85748 Garching, Germany}
\email[]{shimizu@mpe.mpg.de}

\author[orcid=0000-0002-0018-3666]{E. Sturm}
\affiliation{Max-Planck-Institut f\"ur extraterrestrische Physik, Giessenbachstrasse 1, 85748 Garching, Germany}
\email[]{sturm@mpe.mpg.de}

\author[orcid=0000-0002-1485-9401]{L. J. Tacconi}
\affiliation{Max-Planck-Institut f\"ur extraterrestrische Physik, Giessenbachstrasse 1, 85748 Garching, Germany}
\email[]{linda@mpe.mpg.de}

\correspondingauthor{Antonio Armeni}

\begin{abstract}
Understanding how young stellar outflows remove angular momentum requires resolving their rotation close to the launching region. Th~28 is a test case because optical measurements suggested a sense of jet rotation opposite to that of the disk, while later observations revealed precession in the inner jet, which can mimic jet rotation. We present adaptive-optics-assisted integral-field spectroscopy of Th~28 in the $H$ and $K$ bands obtained with the Enhanced Resolution Imager and Spectrograph (ERIS) at the Very Large Telescope (VLT) at an angular resolution of {$\sim 0.05^{\prime\prime}$ ($\sim 8$~au)} and a resolving power of $R \simeq 10\,000$. The data spatially and spectrally resolve the collimated [Fe~{\sc ii}]~$1.644\,\micron$ jet and the broader H$_2$~$1$--$0$~S(1)~$2.122\,\micron$ flow within $0.8^{\prime\prime}$ from the jet base. Position--velocity cuts {transverse to the jet axis} reveal systematic velocity gradients across both components. Close to the outflow base, the atomic and molecular components show Doppler gradients in the same direction. The implied rotation sense agrees with that of the disk, and is opposite to the previously reported optical jet gradient. Under the cold magnetocentrifugal interpretation, the jet launching radii span {$r_0 \simeq 0.03$--$0.14$~au} and extend beyond the estimated corotation radius, $R_{\rm co} \simeq 0.040$~au, while the H$_2$ solutions are predominantly launched from farther out. This favors an extended MHD disk wind over a narrow X-wind and supports a picture in which Th~28 hosts a rotating, radially stratified outflow.
\end{abstract}

\keywords{\uat{Near infrared astronomy}{1093} --- \uat{Pre-main-sequence stars}{1290} --- \uat{Protoplanetary disks}{1300} --- \uat{Stellar jets}{1607} --- \uat{T Tauri stars}{1681}}

\section{Introduction}
\label{sec:introduction}

Jets and winds remove mass and angular momentum from young star--disk systems, enabling accretion onto the central protostar. In magnetohydrodynamic (MHD) models, material is centrifugally accelerated along large-scale magnetic field lines anchored either {throughout} the disk or near its inner truncation radius
\citep{BlandfordPayne1982,Ferreira1997,Romanova+2009,Frank+2014,
RayFerreira2021}. {In the cold MHD approximation}, measurements of the poloidal and toroidal velocities, $v_p$ and $v_\phi$, at cylindrical radius $r$ from the outflow axis constrain the disk launching radius $r_0$ and the matter lever arm $\lambda_\phi$, a measure of the angular momentum carried by the gas \citep{Anderson+2003,Ferreira+2006}.
Therefore, spatially resolved measurements of outflow rotation can link the observed kinematics to the launching region, constrain the specific angular momentum carried by the gas, and provide tests of MHD launching models.

Gradients in the Doppler shift profile transverse to the direction of the outflow propagation of $\sim3$--$30\,\mathrm{km\,s^{-1}}$ have been reported across several young stellar outflows and interpreted as rotation of the flow \citep[][and references therein]{CoffeyBacciotti2026}. However, precession, unresolved asymmetric shocks, and interaction with an inhomogeneous environment can produce similar gradients without tracing steady toroidal motion \citep[e.g.,][]{Soker2005, Cerqueira+2006, Fendt2011, DeColle+2016}. Therefore, a robust interpretation of rotation requires an approximately stationary, axisymmetric flow and a gradient consistent with the rotation sense of the underlying disk. This motivates observations that spatially and spectrally resolve the outflow as close as possible to the driving source, where its kinematics is not altered by interactions with the ambient medium.

Th~28 (also known as THA~15-28 and Sz~102) is a test case of this interpretation. It is a strongly accreting T Tauri star in the Lupus~III cloud at $\sim160$~pc, surrounded by a nearly edge-on disk which drives the bipolar jet HH~228 close to the plane of the sky \citep{Krautter1986,GrahamHeyer1988,Dzib+2018}. The two lobes are strongly asymmetric in brightness, velocity, excitation, and morphology \citep{Coffey+2010,Murphy+2021,Murphy+2024,Murphy+2026}. Hubble Space Telescope (HST) observations revealed systematic optical velocity differences across both lobes, initially interpreted as jet rotation \citep{Coffey+2004,Coffey+2007}. The Atacama Large Millimeter/submillimeter Array (ALMA) subsequently resolved the Keplerian disk in carbon monoxide (CO) and showed that it rotates in the opposite sense \citep{Louvet+2016}. Therefore, Th~28 has become a benchmark for distinguishing genuine outflow rotation from complex jet dynamics.

Optical integral-field observations with the Multi-Unit Spectroscopic Explorer \citep[MUSE,][]{Bacon+2010} at the Very Large Telescope (VLT) later showed precession in the jet, interpreted as a possible alternative origin of the optical gradients \citep{Murphy+2021}. 
Near-infrared integral-field spectroscopy with the Spectrograph for INtegral Field Observations in the Near Infrared \citep[SINFONI,][]{Eisenhauer+2003} at the VLT revealed multiple components in the inner outflow. [Fe~{\sc ii}] emission traces the fast, collimated atomic jet, whereas molecular hydrogen (H$_2$) emission originates in an extended structure approximately aligned with the disk plane, interpreted as shocked disk-atmosphere emission, together with fainter emission along the outflow axis that may trace a slow, wide-angle molecular wind \citep{Melnikov+2023}. 

Optical high-resolution HST slit spectroscopy provided detailed velocities at selected positions across the jet but lacked two-dimensional coverage, while {integral field} observations mapped both components at insufficient spectral resolution to compare their kinematics. {A similar limitation affects integral-field observations with the James Webb Space Telescope (JWST). The Near-Infrared Spectrograph (NIRSpec) provides a resolving power of $R \simeq 2700$ in its highest-resolution mode \citep{Boker+2022}, while the Mid-Infrared Instrument Medium-Resolution Spectrometer (MIRI/MRS) provides $R \simeq 1300$--$3700$ \citep{Argyriou+2023}.}

Here, we present novel adaptive-optics-assisted near-infrared integral-field spectroscopy of Th~28 obtained with the Enhanced Resolution Imager and Spectrograph \citep[ERIS,][]{Davies+2023} at the VLT, combining an angular resolution of $\sim 0.05^{\prime\prime}$ with $R = \lambda/\Delta\lambda \simeq 10\,000$. 
These observations spatially and spectrally resolve the atomic jet and molecular flow at the base of the outflow, {demonstrating for the first time that ERIS can probe the transverse kinematics of young stellar outflows and constrain their launching properties.}

\section{Observations and Data Reduction}
\label{sec:obs}

Th~28 was observed on 21 May 2025 with SPIFFIER, the integral-field spectrograph of ERIS on VLT/UT4, as part of the INAF guaranteed-time observing (GTO) program 115.281J.001 (PI A. Caratti o Garatti). Laser-guide-star adaptive optics was used with the high-resolution \texttt{H\_middle} and \texttt{K\_middle} settings, covering $1.56$--$1.77\,\micron$ and $2.06$--$2.34\,\micron$ at $R\simeq10\,400$ and $11\,200$, respectively, corresponding to velocity resolutions of $\sim 29$ and $27~\rm{km~s^{-1}}$. The observations used a $0.8^{\prime\prime}\times0.8^{\prime\prime}$ field of view with a spatial sampling of $12.5$~mas ($\sim2$~au at 160~pc).
Each band comprised seven dithered 120~s science exposures and three dedicated sky exposures, for 840~s on source. Data reduction used the ESO ERIS/SPIFFIER pipeline \citep{Wiezorrek+2024} v1.9.0, run within \textsc{EsoReflex} \citep{Freudling+2013}. 

The wavelength axis was converted to the local standard of rest, {and transformed into the reference frame of the source by accounting for its systemic velocity, $v_{\rm LSR\star} = 2.9 ~ \mathrm{km\,s^{-1}}$ \citep{Louvet+2016}}. 

Telluric correction, flux calibration, and point spread function (PSF) measurements were obtained from the B9V standard HD~149425, located $\sim 5.5^\circ$ from Th~28 and observed after the science observations. Two-dimensional Gaussian fits to its continuum yielded full width at half maximum (FWHM) values of {$0.048^{\prime\prime}$ in $H$ and $0.056^{\prime\prime}$ in $K$} for the PSF ($\sim8$~au at 160 pc).

To correct residual astrometric offsets in the $H$- and $K$-band cubes, we fitted the continuum images at $1.65\,\mu$m and $2.15\,\mu$m, respectively, with a two-dimensional elliptical Gaussian plus a plane to account for the local gradient of the extended emission. {The fitted major- and minor-axis FWHMs are $106 \times 90$~mas in the $H$ band and $84 \times 78$~mas in the $K$ band, respectively. Both axes are broader than the measured PSF in each band, indicating that the continuum emission is spatially resolved in both bands.}

We registered the two cubes by aligning the fitted Gaussian peak in each band with the Gaia DR3 position of Th~28 \citep{GaiaDR3_2023}, propagated to the ERIS observing epoch using the Gaia proper motion and expressed in J2000. At this epoch, the $1\sigma$ uncertainties are $4.5$~mas in $\rm{RA}\cos(\rm{Dec})$ and $3.1$~mas in Dec, which combined in quadrature amount to $\sim 0.44$ times the ERIS spatial sampling. Throughout this work, {we adopt the Gaia DR3 position as the spatial origin. Scattered light may contribute to both the optical and near-infrared continuum emission, so the adopted origin may be offset from the true stellar position.}

Line subcubes were extracted around the [Fe~{\sc ii}]~$1.644\,\micron$ and H$_2$~1--0~S(1)~$2.122\,\micron$ lines over velocity ranges of $\pm 350$ and $\pm 300\,\mathrm{km\,s^{-1}}$, respectively. At each spatial element, a first-order polynomial fitted to line-free channels was subtracted as the continuum. Moment 0 maps were obtained by integrating [Fe~{\sc ii}] from $-250$ to $+250\,\mathrm{km\,s^{-1}}$ and H$_2$ from $-100$ to $+100\,\mathrm{km\,s^{-1}}$.

We corrected the [Fe~{\sc ii}] subcube for the uneven slit illumination effect using a two-dimensional velocity-offset map derived from the line surface brightness (Appendix~\ref{app:usi}). The correction is negligible for the spatially extended H$_2$ emission.

\section{Results} 
\label{sec:results}

\begin{figure*}[!t]
    \centering
    \includegraphics[width=\linewidth]{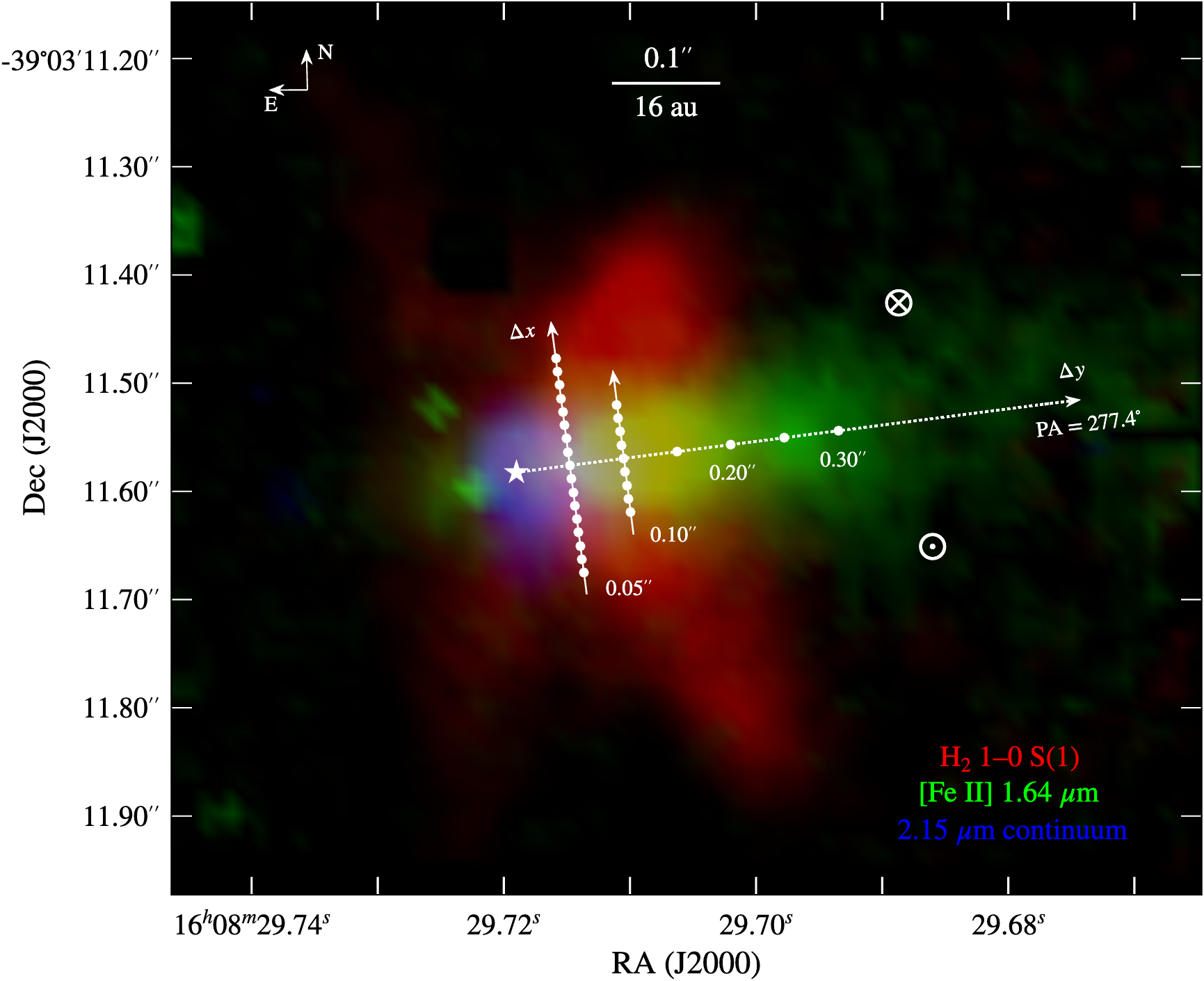}
    \caption{Three-color ERIS/SPIFFIER view of the base of the outflow from Th~28. {The white star marks the Gaia DR3 position of Th~28. The $K$-band continuum is shown in blue, and the dotted arrow indicates the position angle of the jet axis.} Integrated continuum-subtracted emission from [Fe~{\sc ii}]~$1.644\,\micron$ and H$_2$~$1$--$0$~S(1)~$2.122\,\micron$ is shown in green and red, respectively. The atomic jet traces the western redshifted lobe. The green X-shaped features near the star are instrumental artifacts. The transverse cuts at projected distances of $0.05^{\prime\prime}$ and $0.10^{\prime\prime}$ illustrate the extraction of the position--velocity diagrams in the outflow. The white dots mark spatial samples at $12.5$~mas along each cut. The $\odot$ and $\otimes$ symbols represent motion toward and away from the observer, respectively, indicating the sense of disk rotation \citep{Louvet+2016}.}
    \label{fig:TH28_ERIS}
\end{figure*}

Figure~\ref{fig:TH28_ERIS} reveals two morphologically distinct outflow components. The [Fe~{\sc ii}] emission traces the redshifted lobe of the bipolar atomic jet, which extends westward from the source along an axis close to the plane of the sky. The H$_2$ emission forms a substantially broader structure on the same projected side of the outflow, {which extends beyond the $2.15\,\mu$m continuum in the direction of the jet.} 

\subsection{Morphology of the Atomic Gas}
\label{sec:morphology_atomic}

We determined the projected jet axis from a flux-weighted linear fit to the [Fe~{\sc ii}] moment 0 emission between $0.05^{\prime\prime}$ and $0.4^{\prime\prime}$ from the star and above 35\% of the peak within this annulus. The fit was constrained to pass through the stellar position; 200 bootstrap resamplings yielded a position angle (PA) of {$277.4^{\circ} \pm 0.7^{\circ}$}, in agreement with the $276.7^\circ$ measured by \citet{Murphy+2021}. 
We define $\Delta y$ as the projected distance from the star along this axis, increasing toward the redshifted (western) lobe, and $\Delta x$ as the transverse displacement, positive toward the north (see Fig.\,\ref{fig:TH28_ERIS}).

\begin{figure*}[!t]
    \centering
    \includegraphics[width=\linewidth]{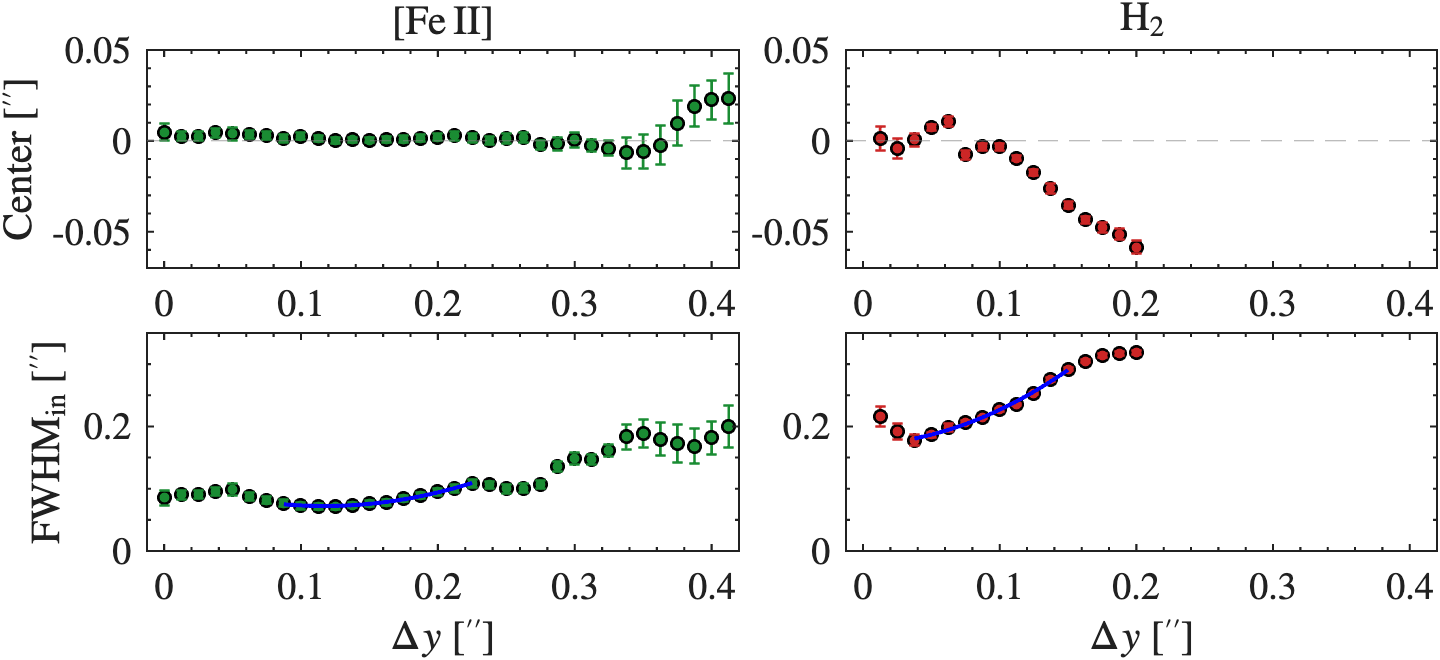}
    \caption{Evolution of the transverse morphology of the Th~28 outflow with projected distance $\Delta y$ from the star along the jet axis. The left panels show the centers (top) and FWHM$_{\rm in}$ (bottom) of the [Fe~{\sc ii}] jet. The right panels show the center and the equivalent FWHM of the H$_2$ emission, derived as described in Appendix~\ref{app:H2_morphology}. Positive centroid offsets are directed northward. {Error bars show $1\sigma$ uncertainties from the Gaussian fits (left) and uncertainties estimated as described in Appendix~\ref{app:H2_morphology} (right).} The blue lines show quadratic fits used to estimate the local opening angle of the outflows.}
    \label{fig:transverse_morphology}
\end{figure*}

We fitted Gaussian transverse profiles to the [Fe~{\sc ii}] jet emission every $12.5$~mas along the jet axis and deconvolved their widths as
$\mathrm{FWHM}_{\rm in} = (\mathrm{FWHM}_{\rm obs}^{2}-\mathrm{FWHM}_{\rm PSF}^{2})^{1/2}$. The resulting transverse diagnostics are shown in the left panels of Fig.~\ref{fig:transverse_morphology}.

Since the jet width is not consistent with a constant
opening angle, we fitted $\mathrm{FWHM}_{\rm in} = a(\Delta y)^2 + b\Delta y + c$
and derived the local projected {half-opening angle} as
\begin{equation}
    \Theta(\Delta y) =
    \arctan\left(\frac{1}{2}
    \frac{d\,\mathrm{FWHM}_{\rm in}}{d\Delta y}\right).
    \label{eq:local_opening_angle}
\end{equation}
We restricted the quadratic fit to {$\Delta y=0.075^{\prime\prime}$--$0.225^{\prime\prime}$, where the jet width increases monotonically.} The fit gives {$\Theta \simeq 6^{\circ}$ at $\Delta y = 0.15^{\prime\prime}$ and $\Theta \simeq 15^{\circ}$ at $\Delta y = 0.20^{\prime\prime}$}. Beyond this region, stronger broadening and larger centroid excursions indicate that the flow departs from a simple axisymmetric expansion.

\subsection{Morphology of the Molecular Gas}
\label{sec:morphology_H2}

The H$_2$ emission is morphologically more complex than the atomic
jet and extends up to a projected distance of $\Delta y \approx 0.20^{\prime\prime}$ from the star. We extracted transverse intensity profiles every $12.5$~mas along the jet axis. Within $\Delta y \lesssim 0.075^{\prime\prime}$, the profiles are approximately Gaussian, although a shoulder is visible at negative transverse offsets (i.e., southward). Farther downstream, they become increasingly non-Gaussian, with multiple local intensity maxima and a pronounced southward extension (Appendix~\ref{app:H2_morphology}). {Across successive cuts, the profiles show no persistent pair of emission peaks that would indicate a resolved cavity.}

To characterize this structure, we measured its transverse widths and centers directly from the intensity profiles, adopting different intensity thresholds to account for their changing shapes. The resulting FWHM and profile centers are shown in the right panels of Fig.~\ref{fig:transverse_morphology}. The procedure is described in Appendix~\ref{app:H2_morphology}.

{After deconvolving the widths, we fitted a quadratic relation over $\Delta y = 0.0375^{\prime\prime}$--$0.15^{\prime\prime}$. Using the same definition adopted for the atomic jet (Eq.~\ref{eq:local_opening_angle}), we obtained $\Theta \simeq 16^\circ$ at $\Delta y=0.05^{\prime\prime}$, $\Theta \simeq 27^\circ$ at $\Delta y=0.10^{\prime\prime}$, and $\Theta \simeq 37^\circ$ at $\Delta y=0.15^{\prime\prime}$.}

\subsection{Atomic Transverse Kinematics}
\label{subsec:jet_rotation}

\begin{figure*}[!t]
    \centering
    \includegraphics[width=\linewidth]{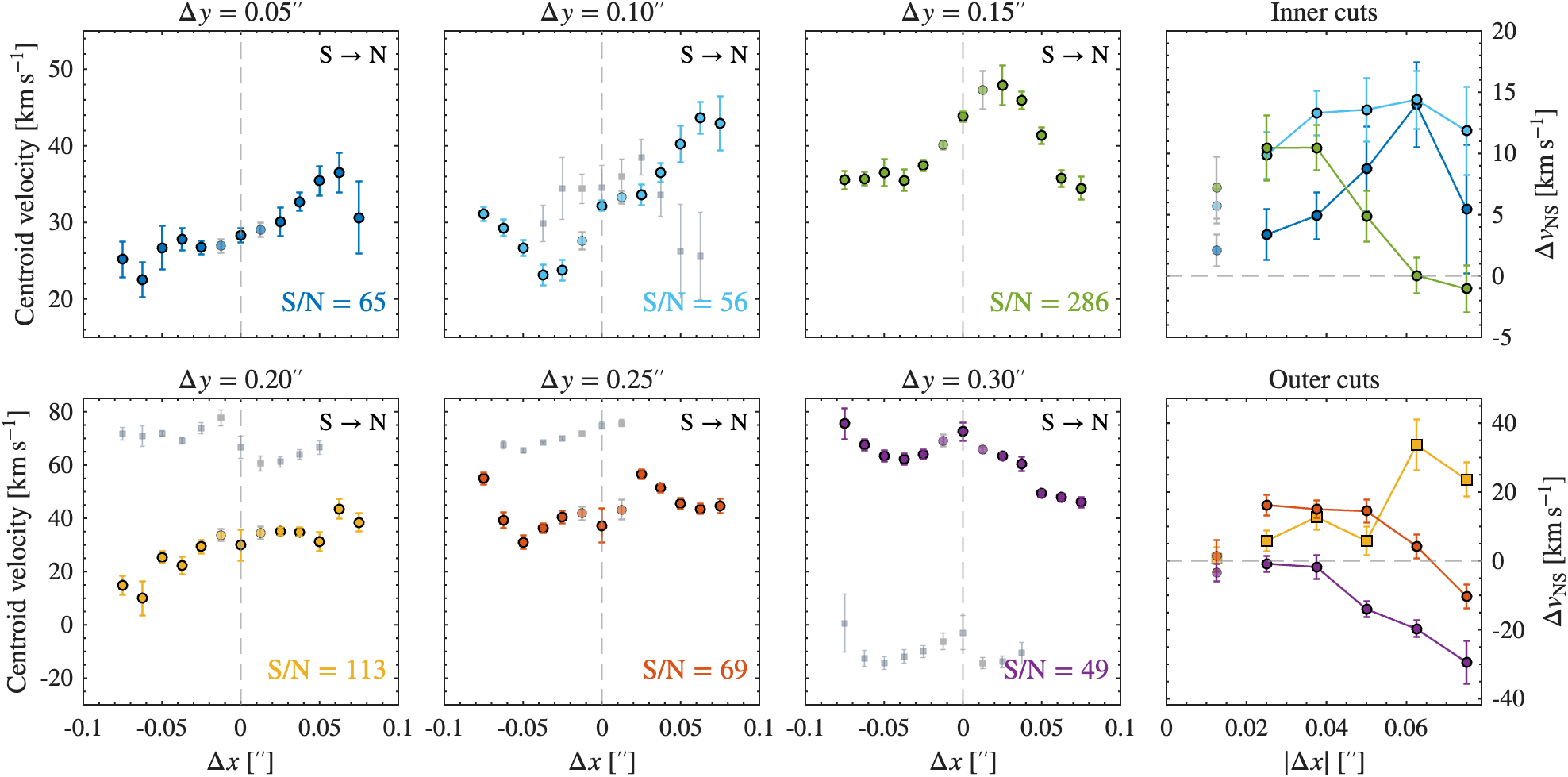}
    \caption{PV$_{\perp}$ diagrams of the [Fe~{\sc ii}] line at six projected distances from the star, together with the corresponding north--south velocity differences. In the first three columns, colored circles show the fitted centroid velocities of the component adopted for the transverse kinematic analysis (Appendix~\ref{app:component_identification}). {The measurements at $|\Delta x| = 12.5$~mas are shown with semi-transparent markers and were excluded from the launching analysis.} The other fitted component is shown as gray squares at $\Delta y=0.10^{\prime\prime}$ as an example for the inner cuts, and in all three outer cuts. Error bars represent the corresponding $1\sigma$ fit uncertainties. All velocities are relative to the systemic velocity of the source. The transverse coordinate $\Delta x$ is measured relative to the jet axis, marked by the vertical dashed line, with positive offsets directed northward. The labels report the S/N at the line peak at $\Delta x=0$. The rightmost panels show the north--south velocity differences (Eq.~\ref{vNS}) calculated from the component shown in color. Positive differences indicate that the northern side is more redshifted, corresponding to the same rotation sense as the circumstellar disk.}
    \label{fig:FeII_TPVs}
\end{figure*}

{For the [Fe II] emission}, we extracted transverse position--velocity (PV$_\perp$) diagrams every $0.05^{\prime\prime}$ {(approximately the FWHM of the PSF in the $H$-band)} between $\Delta y = 0.05^{\prime\prime}$ and $0.30^{\prime\prime}$, sampling the jet at intervals of $12.5$~mas across each cut. At $\Delta y=0.30^{\prime\prime}$, we averaged the spectra across a $0.10^{\prime\prime}$-wide pseudo-slit to match the HST slit width \citep{Coffey+2004}.

{To account for asymmetries in the [Fe~{\sc ii}] line profiles, we compared fits with one and two Gaussian components. We retained the two-component fit only if its reduced $\chi^2$ was at least $20\%$ lower than that of the single-component fit, except at $\Delta y=0.25^{\prime\prime}$, where we required a $50\%$ reduction (Appendix~\ref{app:component_identification}).}
When two components are retained, we distinguish them using their FWHMs and the spatial continuity of these widths across each transverse cut. {Based on visual inspection of the PV$_\perp$ diagrams and fitted profiles, we report fitted velocities only within $|\Delta x|\leq75$~mas, where the two components can be reliably distinguished.} 

To quantify the transverse asymmetry, we computed the velocity difference between positions symmetrically located on the northern and southern sides of the jet,
\begin{equation}
    \Delta v_{\rm NS}(|\Delta x|) = v(+|\Delta x|) - v(-|\Delta x|),
    \label{vNS}
\end{equation}
where positive values indicate that the northern side is more redshifted (Fig.\,\ref{fig:FeII_TPVs}, {rightmost panels}). 

{The two innermost cuts, at $\Delta y=0.05^{\prime\prime}$ and $0.10^{\prime\prime}$, show positive $\Delta v_{\rm NS}$ in the narrower component across several symmetric pairs (Fig.~\ref{fig:FeII_TPVs}). Although the amplitude varies with transverse offset and between the two cuts, the north-south differences in both cuts have the sign expected from disk rotation \citep{Louvet+2016}. At $\Delta y=0.15^{\prime\prime}$, significant differences of the same sign persist at $|\Delta x|\leq50$~mas and are consistent with zero at larger offsets.}

Farther downstream, the kinematics become increasingly complex. At $\Delta y=0.20^{\prime\prime}$ and $0.25^{\prime\prime}$, the profiles reveal two predominantly redshifted components. One has typical centroid velocities around $40~\mathrm{km\,s^{-1}}$, comparable to those in the inner cuts, while the other has higher velocities, typically $60$--$80~\mathrm{km\,s^{-1}}$ (Fig.~\ref{fig:FeII_TPVs}).
For the less redshifted component, a weaker transverse gradient with the same sign as in the inner cuts remains at $\Delta y = 0.20^{\prime\prime}$, whereas $\Delta v_{\rm NS}$ changes sign across the cut at $0.25^{\prime\prime}$. The cut at $0.30^{\prime\prime}$ instead shows a smooth transverse gradient of the opposite sign in the redshifted component, reproducing the counter-rotation signature observed with HST.

\subsection{Molecular Transverse Kinematics}
\label{subsec:wind_rotation}

\begin{figure*}[!t]
    \centering
    \includegraphics[width=\linewidth]{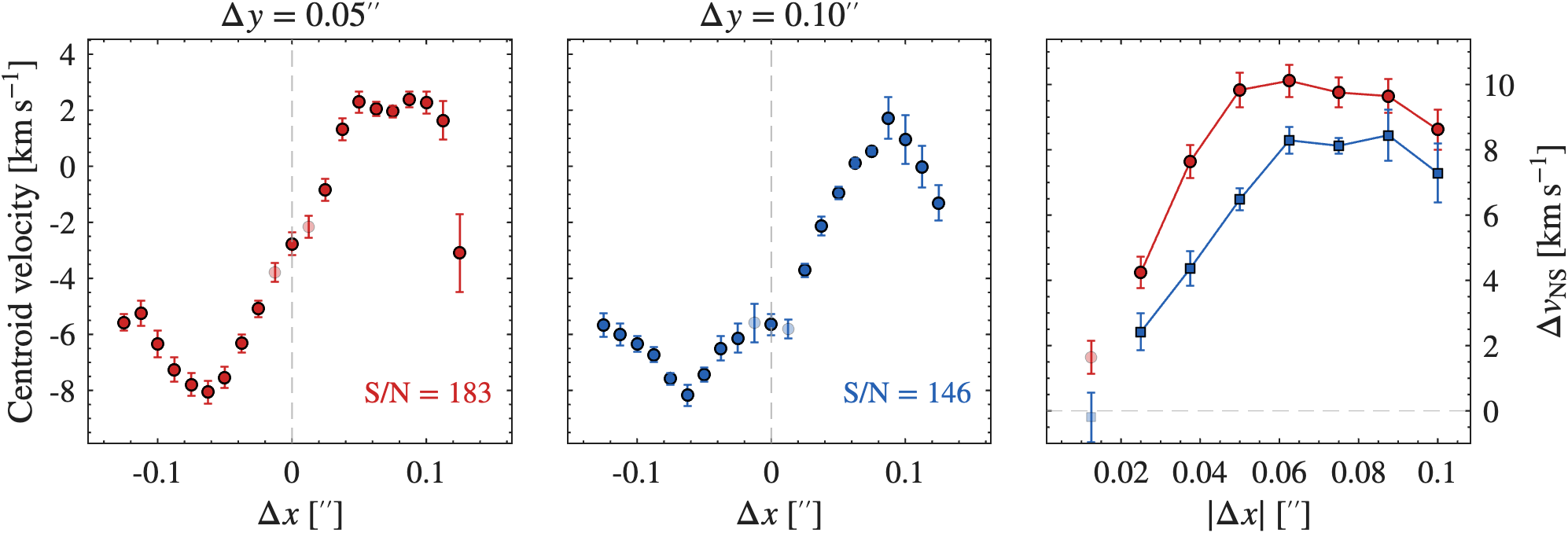}
    \caption{Same as Fig.~\ref{fig:FeII_TPVs}, but for the PV$_{\perp}$ diagrams of the H$_2$ $1$--$0$ S(1) line at projected distances of $\Delta y=0.05^{\prime\prime}$ and $0.10^{\prime\prime}$ from the star. At each transverse position, the line profile was fitted with a single Gaussian.}
    \label{fig:H2_TPVs}
\end{figure*}

{We analyze the transverse kinematics of H$_2$ in two PV$_\perp$ cuts, at $\Delta y=0.05^{\prime\prime}$ and $0.10^{\prime\prime}$, using offsets within $|\Delta x|\leq100$~mas, where a single Gaussian adequately describes the line profiles. At larger $|\Delta x|$ and beyond $\Delta y=0.10^{\prime\prime}$, the profiles depart from a Gaussian shape.} 

Figure~\ref{fig:H2_TPVs} shows the PV$_{\perp}$ diagrams at $\Delta y = 0.05^{\prime\prime}$ and $0.10^{\prime\prime}$. The mean velocity across these transverse cuts is blueshifted, while the [Fe~{\sc ii}] jet is redshifted on the same projected side of the outflow. We interpret this as a wider-angle outflow whose near-facing surface approaches the observer (Appendix\,\ref{app:deprojection}).

{In both cuts}, the centroid shows a clear, continuous transverse gradient with the same sense as the disk rotation ($\Delta v_{\rm NS} > 0$), {with north-south velocity differences reaching $\sim 10 \,\mathrm{km\,s^{-1}}$}.

\subsection{Deprojected Velocities and Launching Properties}
\label{subsec:launching_properties}

We paired the velocities at symmetric transverse offsets to derive their poloidal and toroidal components. {For [Fe~{\sc ii}], we restricted the quantitative analysis to the narrower component in the three innermost cuts, where velocity differences with the sign of disk rotation persist across multiple symmetric pairs (Fig.~\ref{fig:FeII_TPVs}). For both [Fe~{\sc ii}] and H$_2$, we retained only measurements with $|v_{\phi}| > 2\sigma_{v_{\phi}}$ and excluded the pairs at $|\Delta x| = 12.5$~mas, whose separation is substantially smaller than FWHM$_{\rm PSF}$ in both $H$ and $K$ bands (Sect.~\ref{sec:obs}).}
{In both H$_2$ cuts, the pair at $|\Delta x|=25$~mas yields the lowest measured $v_\phi$, approximately $50\%$ and $63\%$ below the means in the respective cuts. Their separation is comparable to the FWHM of the PSF in the $K$ band, so spatial blending may still attenuate the measured velocity difference. For this reason, we omit these pairs from both H$_2$ cuts when quoting the ranges of launching radii and lever arms.}

We adopted an inclination $i_{\rm axis} = 83.5^\circ \pm 2.5^\circ$ to the line of sight \citep{Murphy+2021} and
$M_\star = 1.6 \pm 0.2\,M_\odot$ \citep{Louvet+2016}. {For the atomic jet, we assumed poloidal motion parallel to the outflow axis. For the H$_2$ flow, we assumed that the emission is dominated by the near-facing surface and that the poloidal motion follows this surface, adopting flow inclinations of $80.9^\circ$ and $69.1^\circ$ at $\Delta y=0.05^{\prime\prime}$ and $0.10^{\prime\prime}$, respectively, based on the measured local half-opening angles (Appendix~\ref{app:deprojection}).}
Using the poloidal and toroidal velocities derived from the measured Doppler shifts, we inferred $r_0$ and $\lambda_{\phi}$ assuming a steady, axisymmetric, cold magnetocentrifugal disk wind \citep{Anderson+2003,Ferreira+2006}. The deprojection geometry and launching calculations are described in Appendices~\ref{app:deprojection} and~\ref{app:launching}. The results are listed in Table~\ref{tab:launching_properties}.

The uncertainty on the inclination alone corresponds to a systematic uncertainty in $v_p$ of $\sim 38\%$ for [Fe~{\sc ii}] and {$\sim27\%$ and $\sim11\%$ for H$_2$ at
$\Delta y=0.05^{\prime\prime}$ and $0.10^{\prime\prime}$, respectively}, while its effect on $v_\phi$ is below $1\%$. Propagating the uncertainties in inclination and stellar mass yields
systematic uncertainties of up to $\sim46\%$ in $r_0$ and $\sim24\%$ in $\lambda_\phi$ for [Fe~{\sc ii}], and up to {$\sim13\%$ in $r_0$ and $\sim4\%$ in $\lambda_\phi$ for H$_2$} (Appendix~\ref{app:systematic_uncertainties}).

For [Fe~{\sc ii}], the selected measurements yield {$v_p \simeq 250$--$380\,\mathrm{km\,s^{-1}}$, $r_0 \simeq 0.03$--$0.14$~au, and $\lambda_\phi \simeq 2.3$--$5.7$}. For H$_2$, {the two cuts yield $v_p \simeq 7$--$19\,\mathrm{km\,s^{-1}}$, $r_0 \simeq 0.05$--$1.36$~au, and $\lambda_\phi \simeq 1.503$--$1.61$}.

\section{Discussion}
\label{sec:discussion}

\subsection{Transverse Velocity Gradients}

The morphology and kinematics of the [Fe~{\sc ii}] emission become increasingly complex with distance from the source. 
{The semi-opening angle of the [Fe~{\sc ii}] jet increases from $\Theta \sim 6^\circ$ at $\Delta y= 0.15^{\prime\prime}$ to $\sim 15^\circ$ at
$0.20^{\prime\prime}$ (Sect.~\ref{sec:morphology_atomic}). The smaller $\Theta$ is consistent with values commonly reported for young-star jets \citep[e.g.,][]{Dougados+2000,Pascucci+2025,Federman+2026}, while the larger $\Theta$ lies toward the upper end of the reported range, close to that measured for FS~Tau~B \citep{Pascucci+2025}.}

These morphological changes are accompanied by the emergence of two distinguishable redshifted velocity components at $\Delta y=0.20^{\prime\prime}$--$0.25^{\prime\prime}$ and by less coherent transverse velocity patterns (Fig.~\ref{fig:FeII_TPVs}). 
{In addition, the comparison of our ERIS data with the HST/STIS observations of Th 28 (Sect.~\ref{subsec:jet_rotation}) recovers the opposite gradient reported by \citet{Coffey+2004}.} Together, these properties suggest that shocks or interaction with the surrounding medium may affect the kinematics and mask an underlying rotation signature {in the downstream flow. The opposite transverse gradient likely reflects these disturbances rather than an actual reversal of the gas rotation.} 

{The implications extend to other T~Tauri jets. Simulations show that precession and asymmetric shocks can produce transverse velocity shifts resembling rotation \citep[e.g.,][]{Cerqueira+2006,DeColle+2016}. Therefore, studying the flow close to its launching region, before downstream disturbances dominate the observed
kinematics, is important for identifying rotation signatures.}



Closer to the source ($\Delta y \leq 0.15^{\prime\prime}$), the inner [Fe~{\sc ii}] jet and surrounding H$_2$ component exhibit coherent transverse velocity gradients with the same sense, matching the rotation of the circumstellar disk. This agreement is unaffected by the uncertainty on the inclination, which does not change the sign of $v_\phi$. Since the two tracers differ in morphology, excitation, and poloidal velocity, this correspondence supports rotation in nested outflow layers. A localized asymmetric shock could produce a transverse velocity difference, but would not naturally explain the matching gradient in both tracers. 

{The H$_2$ emission exhibits a complex morphology, and it extends beyond the $2.15\,\mu$m continuum in the direction of the jet (Fig.~\ref{fig:TH28_ERIS}), supporting its association with the outflow.} Close to the axis, the mean radial velocity {of the H$_2$ line profiles} across the PV$_{\perp}$ diagram is blueshifted on the same projected side where the [Fe~{\sc ii}] jet is redshifted. Since the outflow axis lies close to the plane of the sky, this is compatible with emission from the near side of a wide-angle flow tilted toward the observer (Appendix~\ref{app:deprojection}). This interpretation requires the approaching surface to dominate the observed H$_2$ emission. The origin of this brightness asymmetry is not constrained by the present data. {This} geometry, together with the transverse velocity gradients that match the sense of disk rotation, favors a molecular wind interpretation. 

\subsection{Implications for Launching Models}

The inferred launching radii support an onion-like outflow, {with a fast atomic jet originating within $0.14$~au, and a slower molecular component launched predominantly beyond $0.16$~au and extending to $1.36$~au.} {We note that transverse cuts at different heights may sample different streamlines.}
Uncertainties in inclination and stellar mass produce correlated changes that preserve the evidence for stratification both within each tracer and between the atomic and molecular components. 

The inferred radial extent of the launching region can also be compared with the characteristic scale of the star--disk interaction. Using the spectroscopic $v\sin i_\star$ and surface gravity measured by \citet{Frasca+2017}, we estimate a stellar rotation period of $P_{\star} \simeq 2.3$~d. The corresponding disk corotation radius, where the Keplerian orbital period equals $P_{\star}$, is $R_{\rm co} \simeq 0.040$~au (Appendix~\ref{app:corotation}). Although the innermost inferred launching radii of the atomic jet are compatible with $R_{\rm co}$, the solutions extend outward to $\sim 0.14$~au, substantially beyond the corotation region.

This radial extent disfavors a classical X-wind interpretation, in which the outflow is launched from a narrow annulus near $R_{\rm co}$ \citep{Shu+1994, Shang+2002}. The observed range of footpoints is more naturally consistent with an extended MHD disk wind whose inner streamlines may originate close to the star--disk interaction region. This conclusion is not altered by the uncertainties in either $R_{\rm co}$ or the inferred values of $r_0$, since the solutions remain distributed over a broad radial range.

The inferred lever arms can be interpreted in terms of the angular-momentum partition between matter and magnetic field. The observed gas rotation constrains the matter lever arm, $\lambda_\phi = rv_\phi/(\Omega_0r_0^2)$, rather than the total magnetic lever arm, $\lambda = L/(\Omega_0r_0^2)$. In a steady MHD wind
\begin{equation}
    L = r\left[v_\phi- \frac{B_\phi B_p}{4\pi\rho v_p}\right],
\end{equation}
that is, $\lambda_\phi < \lambda$ {when} magnetic stresses still carry part of the angular momentum \citep{Anderson+2003,Ferreira+2006,Tabone+2020}.

This distinction matters for interpreting the mass loading in the molecular wind. In steady, radially self-similar disk winds, the total lever arm is related to the local ejection index, $\xi = d\ln\dot{M}_{\rm acc}/d\ln r$, through $\lambda \simeq 1+(2\xi)^{-1}$ \citep{Ferreira1997,CasseFerreira2000A}. For constant $\xi$ and symmetric ejection from the two disk faces, the one-sided ejection efficiency is
\begin{equation}
    \frac{\dot M_{\rm out}}{\dot M_{\rm acc} (r_{\rm in})}
    \simeq \frac{1}{2}
    \left[\left(\frac{r_{\rm out}}{r_{\rm in}}\right)^\xi-1\right],
\end{equation}
where $r_{\rm in}$ and $r_{\rm out}$ are the inner and outer radii of the launching region. If we identified the measured H$_2$ matter lever arms with $\lambda$, even the largest value, $\lambda_\phi \simeq 1.61$, would give $\xi \simeq 0.82$. Applying this value of $\xi$ across the $0.16$--$1.36$~au launch interval inferred for most of the H$_2$ measurements would imply $\dot M_{\rm out}/\dot M_{\rm acc}(r_{\rm in}) \sim 2.4$. Such an implausibly high ratio suggests that identifying $\lambda_\phi$ with the total magnetic lever arm is inappropriate for the molecular flow.

In the MHD disk-wind solution of \citet{Tabone+2020}, $\lambda_\phi$ reaches approximately $50\%$, $70\%$, and $90\%$ of the total magnetic lever arm at $z/r_0 \simeq 7$, $20$, and $550$, respectively. Here, $z = d\,\Delta y/\sin i_{\rm axis}$ is the physical height along the outflow axis. Eleven of the twelve retained H$_2$ measurements lie at $z/r_0 \simeq 6$--$77$, where the model illustrates that magnetic stresses can still carry an appreciable fraction of the angular momentum. The smallest inferred launch radius ($r_0\simeq 0.05$~au) gives $z/r_0 \simeq 300$, almost four times the second highest value in the H$_2$ sample.
This unusually large ratio could reflect an underestimate of $r_0$. For example, if wind asymmetries shift the line centroids so that the measured transverse velocity difference is reduced, we would underestimate $v_\phi$ and, in turn, $r_0$. For the bulk of the H$_2$ measurements, the low $\lambda_\phi$ values and the inferred range of $z/r_0$ are consistent with a molecular wind in which the magnetic field still carries a significant fraction of the angular momentum. 

{The H$_2$ 1--0 S(1) flux in the western lobe yields an estimated mass-loss rate of $\dot{M}_{\rm H_2,hot} \sim 5\times10^{-10}\,M_\odot\,\mathrm{yr^{-1}}$, that is, $\sim 0.25\%$ of $\dot M_{\rm acc}$ (Appendix~\ref{app:h2_mass_loss}). This estimate accounts only for the hot H$_2$ traced by the 1--0 S(1) line. JWST observations of protostellar outflows show that cooler H$_2$ can contain substantially more mass than the hot component \citep{Francis+2026}.}

In contrast, the [Fe~{\sc ii}] measurements extend to larger normalized heights ($z/r_0 \simeq 60$--$750$), where the flow may be closer to the matter-dominated regime. If the [Fe~{\sc ii}] matter lever arms are representative of the total lever arm, their median value, {$\lambda_\phi \simeq 3.6$}, gives {$\xi \simeq 0.19$}. Across the inferred launching region, {$r_0\simeq0.03$--$0.14$~au}, this corresponds to $\dot M_{\rm out}/\dot M_{\rm acc} (r_{\rm in}) \sim 0.17$, comparable in magnitude to the one-sided efficiency of $\sim 0.1$ independently inferred for Th~28 by \citet{Murphy+2026}.

\section{Conclusions}
\label{sec:summary}

We have presented adaptive-optics-assisted ERIS/SPIFFIER observations that spatially and spectrally resolve the atomic and molecular components of the western outflow of Th~28, a system previously considered a counterexample to the interpretation of transverse velocity gradients as signatures of rotation. 

The inner [Fe~{\sc ii}] jet and H$_2$ wind show transverse velocity gradients with the same sense as the rotation of the circumstellar disk, providing new support for the rotation interpretation in this system. 
The combined morphology and kinematics support a radially stratified outflow. Under the cold magnetocentrifugal interpretation, {the fast [Fe~{\sc ii}] jet ($v_p \simeq 250$--$380\,\mathrm{km\,s^{-1}}$) has inferred launching radii of $0.03$--$0.14$~au}, whereas the slower H$_2$ component ({$v_p \simeq 7$--$19\,\mathrm{km\,s^{-1}}$}) traces streamlines anchored mainly at {$\sim0.16$--$1.36$~au}. The evidence for stratification persists under correlated variations
in inclination and stellar mass, although the absolute launching scales remain uncertain. The inferred radial extent {of the atomic jet} favors an extended disk wind over a single narrow X-wind launching region.
{The smaller matter lever arms inferred for H$_2$ may reflect incomplete transfer of angular momentum from the magnetic field to the gas at the heights probed by ERIS.}

The analysis of Th~28 highlights the importance of resolving outflows close to their launching regions, because rotation signatures can be hidden by more complex kinematics farther from the star. {It also demonstrates how high-resolution near-infrared integral-field spectroscopy with ERIS can test rotation signatures in young stellar outflows. Future integral-field spectroscopy with the MCAO-Assisted Visible Imager and Spectrograph \citep[MAVIS,][]{Rigaut+2021} at the VLT in the optical, or the High Angular Resolution Monolithic Optical and Near-infrared Integral field spectrograph \citep[HARMONI,][]{Neichel+2026} at the Extremely Large Telescope in the near-infrared, will extend this approach to additional jet tracers at even smaller spatial scales.}

\begin{acknowledgments}
    {We thank the anonymous referee for the constructive comments, which helped us clarify the presentation of the results.}
    This work is based on observations collected at the European Southern Observatory under ESO programme 115.281J.001. We acknowledge financial support from Large Grant INAF-2024 “Spectral Key features of Young stellar objects: Wind-Accretion LinKs Explored in the infraRed (SKYWALKER)” and from the project “Space Observations of Proto-planetary Accretion Disc Evolution (SPADE)” in the framework of the “PROgramma di RIcerca Spaziale di base (PRORIS)”, financed by the Italian Ministry of University and Research (Ministero dell’Università e della Ricerca; MUR).
\end{acknowledgments}

\begin{contribution}
    AA led the writing of the manuscript, carried out the reduction of the ERIS/SPIFFIER data cubes, and performed the data analysis. ACG organized the observations and contributed to the interpretation of the results and preparation of the manuscript. FB and DC contributed to the scientific interpretation and discussion of the results and critically reviewed the manuscript. All authors discussed the results and commented on the manuscript. 
\end{contribution}

\facilities{VLT:Yepun (ERIS/SPIFFIER)}

\appendix

\section{Uneven slit illumination}
\label{app:usi}

A non-uniform illumination of an image-slicer slitlet can produce an artificial wavelength displacement, because photons entering at different transverse positions within the slitlet are mapped onto slightly different positions along the spectral direction \citep{Bacciotti+2002, Marconi+2003, AgraAmboage+2014, Birney+2024b}. This effect, hereafter uneven slit illumination (USI), is potentially relevant to our analysis because the transverse velocity differences measured in the [Fe~{\sc ii}] jet are only a few to several $\rm km\,s^{-1}$. Therefore, we developed a model to estimate the magnitude and sign of the USI shift and to construct a pixel-by-pixel velocity correction for the science cubes.

For each line, we used the continuum-subtracted moment-zero image as a model of the surface-brightness distribution entering the image slicer. The image was linearly interpolated onto a grid ten times finer than the native spatial sampling and projected onto the SPIFFIER slitlet geometry. In the $25$-mas scale, the slitlets have a width $w_{\rm slit}=0.025^{\prime\prime}$ and are sampled by $0.0125^{\prime\prime}$ spatial elements along their length. The slitlets are fixed in the instrumental frame but are not exactly aligned with the RA--Dec grid of the reconstructed cube. Therefore, we calculated their position angle on the sky from the header of the FITS files, using the SPIFFIER orientation prescription given in the ERIS User Manual. In particular, the position angle of North on the detector is given by
\begin{equation}
    \theta_{\rm N} = -\left({\tt TEL.PARANG} - {\tt ADA.ABSROT} - 41.07^\circ \right) + \delta ,
\end{equation}
where $\delta=1.23^\circ$ is the measured SPIFFIER offset relative to the North. Together with the known orientation of the slitlets in the instrumental field, this yields a slitlet position angle of $\simeq 91.38^\circ$ for the Th~28 observations. We used this orientation to construct the slitlet grid directly in sky coordinates.

We define $s_\parallel$ as the spatial coordinate along a slitlet and $u_\perp$ as the coordinate across its width. While $s_\parallel$ is the spatial coordinate in the image slicer, an offset in $u_\perp$ produces an apparent displacement in the spectral direction. For every spatial element along each slitlet, we calculated the flux-weighted centroid of the illumination across the slitlet width,
\begin{equation}
    \overline{u}_{\perp} =
    \frac{ \displaystyle \int I(u_\perp,s_\parallel)\, u_\perp\,{\rm  d}A}
    {\displaystyle \int I(u_\perp,s_\parallel)\, {\rm d}A},
    \label{eq:usi_centroid}
\end{equation}
where the integration extends over the corresponding $0.025^{\prime\prime} \times 0.0125^{\prime\prime}$ spatial element. The resulting apparent velocity displacement is
\begin{equation}
    v_{\rm USI} = s\, \frac{c\,\delta\lambda_{\rm pix}}{\lambda_0\,w_{\rm slit}} \, \overline{u}_{\perp},
    \label{eq:usi_velocity}
\end{equation}
where $\delta\lambda_{\rm pix}$ is the spectral sampling, $\lambda_0$ is the line rest wavelength, and $s$ specifies the instrumental sign convention.


The sign of the effect was determined empirically using independent high-S/N ERIS observations of HL~Tau obtained with the $250$-mas scale (Pr.~ID 112.25DV.001, PI A.~Caratti o Garatti). We measured the relative displacement of the telluric absorption spectrum across the source by cross-correlation and compared it with a USI simulation based on the $K$-band continuum integrated between $2.15$ and $2.16~\micron$. For these observations, the slitlet orientation calculated from the FITS header is $\simeq 91.14^\circ$. The telluric lines are systematically blueshifted above the continuum peak and redshifted below it, with amplitudes of approximately $\pm3~\rm km\,s^{-1}$. The simulation reproduces both the spatial pattern and its amplitude only for $s=-1$ with our definition of $u_\perp$. Therefore, we adopted this empirically calibrated sign for the Th~28 correction. 

The calculation above provides $v_{\rm USI}$ at the centers of the physical slitlet elements, whereas the reduced ERIS cubes are sampled on a regular reconstructed RA--Dec grid. Therefore, we linearly resampled the two-dimensional USI velocity field from the slitlet grid back onto the original spatial WCS of each science cube. This produces a correction map $v_{\rm USI}({\rm RA},{\rm Dec})$ with exactly the same spatial sampling as the corresponding line subcube. The full [Fe~{\sc ii}] correction map contains local shifts reaching approximately $\pm 4 ~\rm km\,s^{-1}$.

We applied the same procedure to the H$_2$ emission. In this case, the molecular emission is substantially more extended and its surface brightness varies on spatial scales larger than the $0.025^{\prime\prime}$ slitlet width. Consequently, the illumination within an individual slitlet is nearly symmetric, and the corresponding velocity correction is negligible compared with the measured H$_2$ transverse velocity differences. 

\section{Transverse analysis of the H$_2$ emission}
\label{app:H2_morphology}

\begin{figure*}
    \centering
    \includegraphics[width=\textwidth]{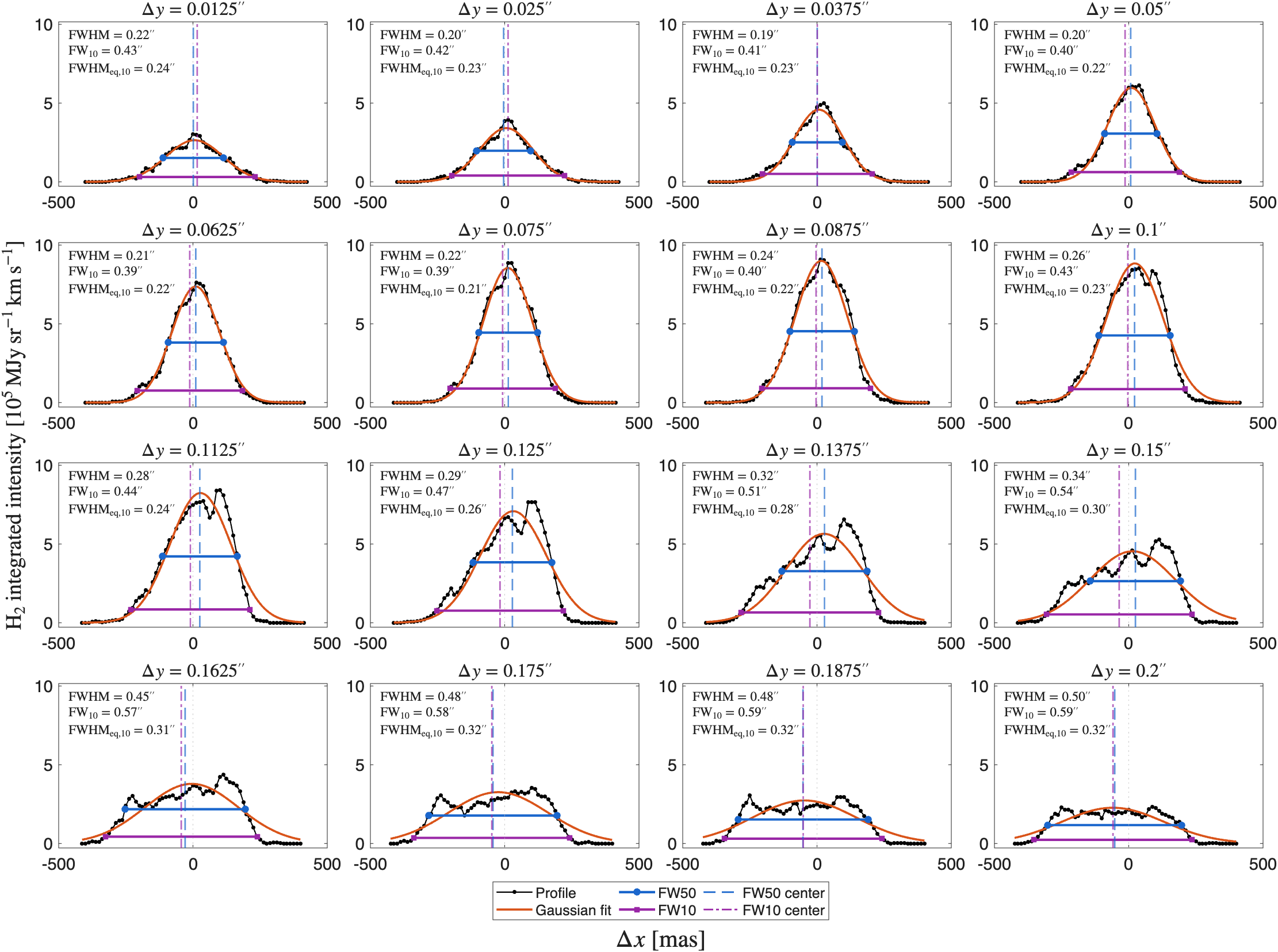}
    \caption{{Transverse intensity profiles of the H$_2$ 1--0 S(1) moment-0 map at projected distances from the star indicated above each panel. Black points show the extracted profiles, and orange curves show single-Gaussian fits. Blue and purple horizontal segments mark the directly measured widths at $50\%$ and $10\%$ of the peak intensity, respectively. The corresponding vertical dashed and dash-dotted lines indicate the profile centers, defined as the midpoints between the two intersections of each profile with the respective intensity threshold. Positive $\Delta x$ is directed northward. Each panel lists the direct FWHM, $\rm{FW}_{10}$, and Gaussian-equivalent width $\rm{FWHM}_{\rm{eq},10} =\rm{FW}_{10}\sqrt{\ln2/\ln10}$. All reported widths are observed values, without PSF correction.}}
    \label{fig:H2_transverse_analysis}
\end{figure*}

Figure~\ref{fig:H2_transverse_analysis} compares the transverse H$_2$ intensity profiles with Gaussian fits and direct width measurements. Within $\Delta y \leq 0.075^{\prime\prime}$, the profiles are approximately Gaussian but exhibit a southern shoulder. To characterize their widths without imposing a symmetric functional form, we measured the direct FWHM as the separation between the two intersections of the profile with the intensity level at half of the maximum. The intersections were located by linear interpolation between adjacent samples. The midpoint of the intersections defines the profile center.

At larger distances, the profiles become increasingly asymmetric and develop multiple local maxima. Here, the direct FWHM does not adequately represent the extended structure, as illustrated
by the profiles at $\Delta y=0.125^{\prime\prime}$--$0.15^{\prime\prime}$. Therefore, we measured the full width at $10\%$ of the peak intensity, FW$_{10}$, which samples the outer portions of the emission profile.
To express this measurement on a scale comparable to the FWHM, we defined a Gaussian-equivalent width,
\begin{equation}
    \rm{FWHM}_{\rm{eq},10} = \sqrt{\frac{\ln 2}{\ln 10}} \, \rm{FW}_{10}.
\end{equation}
This conversion is exact for a Gaussian profile and provides a common width convention for the non-Gaussian profiles. The corresponding profile center is the midpoint between the two $10\%$ intersections.

In the inner profiles, the $10\%$ threshold includes the weak southern shoulder, yielding larger $\rm{FWHM}_{\rm{eq},10}$ than the direct FWHM. Therefore, we adopted the direct FWHM and its associated center for $\Delta y < 0.075^{\prime\prime}$, and $\mathrm{FWHM}_{\mathrm{eq},10}$ and its associated center for $\Delta y \geq 0.075^{\prime\prime}$. Finally, we corrected the adopted widths for the PSF of the K band. The adopted centers and equivalent FWHM are presented in the right panels of Fig.~\ref{fig:transverse_morphology}.

{To estimate the uncertainties in the transverse widths and profile centers, we generated 2500 realizations of each transverse profile by adding Gaussian noise to each sample, with a standard deviation estimated from emission-free regions of the moment-0 map. For each perturbed profile, we repeated the procedure described above to measure its center and deconvolved width, keeping the PSF FWHM fixed at 56~mas. The error bars in the right panels of Fig.~\ref{fig:transverse_morphology} show half the interval between the 16th and 84th percentiles of the resulting distributions.}

\section{Details of the kinematic analysis}
\label{app:kinematic_analysis}

\subsection{Line-Profile Fitting and Identification of the [Fe II] Components}
\label{app:component_identification}

\begin{figure*}
    \centering
    \includegraphics[width=\textwidth]{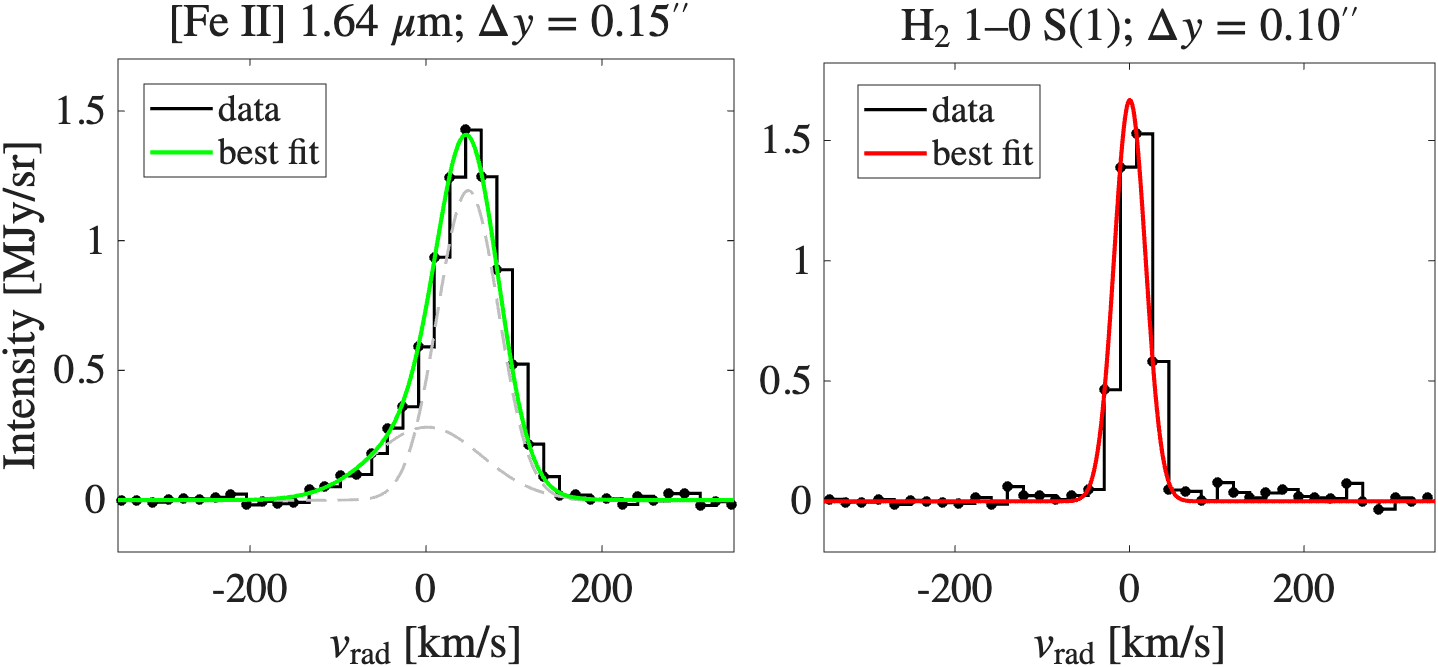}
    \caption{Representative continuum-subtracted [Fe~{\sc ii}]
    $1.644~\mu$m (left) and H$_2$ $1$--$0$ S(1) (right) line profiles extracted along the outflow axis ($\Delta x = 0$), at the axial offsets indicated above each panel. The black curves show the observed spectra. In the left panel, the dashed grey curves show the two Gaussian components and the green curve their sum. In the right panel, the red curve shows the single-Gaussian
    fit to the H$_2$ profile.}
    \label{fig:line_fits}
\end{figure*}

Since the PSF extends over several spatial elements, adjacent spatial elements are not independent. Nevertheless, the transverse emission profile is well sampled by the $0.0125^{\prime\prime}$ scale, corresponding to approximately {four} spatial samples across the FWHM of the PSF. This oversampling enables an accurate characterization of the PSF-convolved emission, while the high spectral S/N allows relative line-centroid shifts to be measured with a precision substantially better than the nominal spectral resolution. For an isolated line the uncertainty on the centroid scales approximately with the FWHM of the line divided by its S/N \citep{Porter+2004}.

At each transverse position, we fitted the [Fe~{\sc ii}] profile with both one and two Gaussian components. We computed the reduced chi-square for both models and retained the two-Gaussian model only when $\chi^2_{\nu,2} \leq 0.8\,\chi^2_{\nu,1}$. For the cut at $\Delta y = 0.25^{\prime\prime}$, we required a reduction of at least 50\% because the second component was poorly constrained in some of the profiles. Otherwise, we adopted the single-Gaussian fit. This empirical criterion limits the use of two components to profiles for which the additional Gaussian substantially improves the fit. The H$_2$ profiles were fitted with a single Gaussian. Representative fits are shown in Fig.~\ref{fig:line_fits}. When two [Fe~{\sc ii}] components were retained, we assigned them using their FWHMs and the spatial continuity of these widths across each transverse cut. We notice that this assignment does not impose a monotonic velocity pattern or a particular sign of the transverse gradient.

In the three innermost cuts ($\Delta y=0.05^{\prime\prime}$--$0.15^{\prime\prime}$), we adopt the narrower component for the quantitative analysis of the transverse kinematics and launching properties. This component exhibits a coherent transverse velocity pattern (Fig.~\ref{fig:FeII_TPVs}), and its centroid is more precisely constrained by the fit. The additional Gaussian accounts for the remaining profile asymmetry, but its centroid is less precisely constrained and does not exhibit a comparably coherent transverse pattern, as illustrated for the cut at $\Delta y=0.10^{\prime\prime}$ in Fig.~\ref{fig:FeII_TPVs}.

At $\Delta y=0.20^{\prime\prime}$ and $0.25^{\prime\prime}$, both components have comparably well-constrained centroids over most of the cut, although their transverse velocity patterns are less coherent than in the inner cuts. Finally, at $\Delta y=0.30^{\prime\prime}$, the more precisely constrained centroids belong predominantly to the redshifted component, which is generally broader than the other fitted Gaussian. Near the jet axis, the latter is blueshifted by $\sim 10~\rm{km\,s^{-1}}$. Both components are shown in the outer cuts in Fig.~\ref{fig:FeII_TPVs} to illustrate the fitted velocity structure.

\subsection{Geometry of the Flow and Deprojection}
\label{app:deprojection}
The [Fe~{\sc ii}] jet and the H$_2$ wind detected on the same projected side of the source have opposite mean radial-velocity signs: the atomic jet is redshifted, whereas the molecular component has a blueshifted mean velocity across the transverse cut. We interpret this configuration as a wide-angle molecular wind surrounding an outflow axis located close to the plane of the sky. The axis points slightly away from the observer, producing the redshifted atomic jet, while the near-facing surface of the molecular wind crosses the plane of the sky and is directed toward the observer.

At each cylindrical distance from the outflow axis, we paired the centroid velocities measured at symmetric transverse offsets $+\Delta x$ and $-\Delta x$. We denote these source-frame velocities by $v_+$ and $v_-$, respectively. The poloidal and toroidal velocity components were calculated as
\begin{equation}
    v_p = \frac{\left|v_+ + v_-\right|}{2\cos i_{\rm flow}},
    \qquad
    v_\phi = \frac{v_+ - v_-}{2\sin i_{\rm axis}},
    \label{eq:deprojected_velocities}
\end{equation}
{where $i_{\rm flow}$ and $i_{\rm axis}$ represent the inclination with respect to the line of sight of the local outflow direction and the overall outflow axis, respectively.} The poloidal velocity is reported as a positive quantity, while the sign of $v_\phi$ retains the direction of the transverse velocity gradient.

Combining the proper motions and radial velocities of the redshifted jet
knots, \citet{Murphy+2021} derived $i_{\rm axis} = 83.5^\circ$. For the atomic jet, we assumed that the poloidal flow is parallel to the outflow axis and therefore adopted $i_{\rm flow} = i_{\rm axis}$.

{For the molecular wind, the local projected half-opening angles are $\Theta_{\rm H_2}\simeq15.6^\circ$ and $27.4^\circ$ at $\Delta y=0.05^{\prime\prime}$ and $0.10^{\prime\prime}$, respectively (Sect.~\ref{sec:morphology_H2}). As a working approximation, we identified these angles with the inclination of the near-facing streamlines relative to the outflow axis in the plane containing the axis and the line of sight.
We assumed that these streamlines dominate the observed molecular emission and that the poloidal motion follows the local wind surface.}

The corresponding flow directions have inclinations $i_{\rm axis} + \Theta_{\rm H_2} \simeq 99.1^\circ$ and $110.9^\circ$, placing them on the approaching side of the plane of the sky. For the deprojection of the molecular poloidal velocity, we used the equivalent inclination
\begin{equation}
    i_{\rm flow,H_2} = 180^\circ-(i_{\rm axis}+\Theta_{\rm H_2}) \simeq
    \begin{cases}
        80.9^\circ, & \Delta y=0.05^{\prime\prime},\\
        69.1^\circ, & \Delta y=0.10^{\prime\prime}.
    \end{cases}
    \label{eq:h2_inclination}
\end{equation}
We applied a single effective inclination to all symmetric pairs within each cut, neglecting variations in the poloidal projection with azimuth around the wind surface. The toroidal velocity of H$_2$ was instead deprojected using the inclination of the rotation axis, $i_{\rm axis} = 83.5^\circ$.

\subsection{Launching Radii and Magnetic Lever Arms}
\label{app:launching}
We interpreted the deprojected velocities in the framework of a steady, axisymmetric, cold magnetocentrifugal disk wind. At each paired transverse offset, the cylindrical distance from the flow axis was calculated as
\begin{equation}
    r=d\,|\Delta x|,
\end{equation}
where $d=160$~pc is the distance to Th~28 \citep{Dzib+2018}, {and $r$ and $\Delta x$ are in au and arcseconds, respectively.}

In a steady, axisymmetric MHD disk wind, the conserved specific angular momentum along a streamline includes both matter and magnetic contributions,
\begin{equation}
    L = r\left(v_\phi-\frac{B_\phi B_p}{4\pi\rho v_p}\right) = \Omega_0 r_{\rm A}^2 = \lambda\Omega_0 r_0^2,
    \label{eq:total_angular_momentum}
\end{equation}
where $\Omega_0$ is the angular velocity at the streamline footpoint, $r_{\rm A}$ is the cylindrical Alfvén radius, and $\lambda=(r_{\rm A}/r_0)^2$ is the total magnetic lever arm \citep{Anderson+2003,Ferreira+2006}. For a Keplerian disk, $\Omega_0r_0^2 = \sqrt{GM_\star r_0}$. The observed gas rotation constrains only the matter contribution, which may be expressed through the local matter lever arm
\begin{equation}
    \lambda_\phi \equiv
    \frac{r\,|v_\phi|}{\Omega_0r_0^2},
\end{equation}
so that
\begin{equation}
    r\,|v_\phi|= \lambda_\phi \sqrt{GM_\star r_0}.
    \label{eq:angular_momentum}
\end{equation}
Only the magnitude of $v_\phi$ enters the launching solution, while its sign is retained as a diagnostic of the sense of rotation. The matter lever arm $\lambda_\phi$ approaches $\lambda$ only in the asymptotic, matter-dominated regime \citep{Ferreira+2006}.

For a cold wind launched from a Keplerian disk, the conservation of energy and angular momentum, assuming a negligible gravitational potential and $v_\phi^2 \ll v_p^2$, yields the kinematic relation  
\begin{equation}
    v_p \simeq \sqrt{2\lambda_\phi - 3} \sqrt{\frac{GM_\star}{r_0}}.
    \label{eq:poloidal_velocity}
\end{equation}
\citep{Anderson+2003, Tabone+2020}. Combining this expression with Eq.~(\ref{eq:angular_momentum}) gives
\begin{equation}
    \lambda_\phi\sqrt{2\lambda_\phi-3} \simeq \frac{r\,|v_\phi|\,v_p}{GM_\star}
    \label{eq:lever_arm}
\end{equation}
\citep{Ferreira+2006}. We solved this equation for $\lambda_\phi$, adopting $M_\star = 1.6\,M_\odot$ for Th~28 \citep{Louvet+2016}, and computed $r_0$ from Eq.~(\ref{eq:angular_momentum}). The resulting values are listed in Table~\ref{tab:launching_properties}. If magnetic stresses still carry part of the angular momentum at the observed heights, the inferred $\lambda_\phi$ underestimates the total magnetic lever arm.

\begin{table*}[t]
    \centering
    \caption{Observed transverse velocities and inferred launching properties.}
    \label{tab:launching_properties}

    \begin{tabular}{ccccccc}
    \hline
    $\Delta x$ & $v_+$ & $v_-$ & $v_p$ & $v_\phi$ & $r_0$ & $\lambda_\phi$ \\
    (mas) & $(\mathrm{km\,s^{-1}})$ & $(\mathrm{km\,s^{-1}})$ &
    $(\mathrm{km\,s^{-1}})$ & $(\mathrm{km\,s^{-1}})$ & (au) & \\
    \hline
    \multicolumn{7}{c}{[Fe~{\sc ii}], $\Delta y=0.05^{\prime\prime}$} \\
    \hline
    25.0 & $30.1 \pm 1.9$ & $26.7 \pm 0.9$ & $251 \pm 9$  & $1.7 \pm 1.0$\tablenotemark{a} & -- & -- \\
    37.5 & $32.7 \pm 1.2$ & $27.8 \pm 1.5$ & $267 \pm 8$  & $2.5 \pm 1.0$ & 0.03 & 2.3 \\
    50.0 & $35.4 \pm 1.9$ & $26.7 \pm 2.9$ & $274 \pm 15$ & $4.4 \pm 1.7$ & 0.07 & 3.5 \\
    62.5 & $36.5 \pm 2.6$ & $22.5 \pm 2.3$ & $260 \pm 15$ & $7.0 \pm 1.7$ & 0.14 & 4.9 \\
    75.0 & $30.6 \pm 4.7$ & $25.2 \pm 2.4$ & $247 \pm 23$ & $2.7 \pm 2.6$\tablenotemark{a} & -- & -- \\
    \hline
    \multicolumn{7}{c}{[Fe~{\sc ii}], $\Delta y=0.10^{\prime\prime}$} \\
    \hline
    25.0 & $33.6 \pm 1.3$ & $23.8 \pm 1.4$ & $254 \pm 8$  & $5.0 \pm 1.0$ & 0.04 & 2.5 \\
    37.5 & $36.5 \pm 1.2$ & $23.2 \pm 1.4$ & $263 \pm 8$  & $6.7 \pm 0.9$ & 0.09 & 3.6 \\
    50.0 & $40.2 \pm 2.4$ & $26.7 \pm 1.0$ & $295 \pm 11$ & $6.8 \pm 1.3$ & 0.10 & 4.6 \\
    62.5 & $43.7 \pm 2.1$ & $29.3 \pm 1.1$ & $322 \pm 10$ & $7.2 \pm 1.2$ & 0.11 & 5.7 \\
    75.0 & $42.9 \pm 3.5$ & $31.1 \pm 0.9$ & $327 \pm 16$ & $6.0 \pm 1.8$ & 0.11 & 5.7 \\
    \hline
    \multicolumn{7}{c}{[Fe~{\sc ii}], $\Delta y=0.15^{\prime\prime}$} \\
    \hline
    25.0 & $47.9 \pm 2.5$ & $37.5 \pm 0.7$ & $377 \pm 12$ & $5.3 \pm 1.3$ & 0.03 & 3.1 \\
    37.5 & $46.0 \pm 1.2$ & $35.5 \pm 1.4$ & $360 \pm 8$  & $5.3 \pm 0.9$ & 0.05 & 3.8 \\
    50.0 & $41.4 \pm 1.1$ & $36.5 \pm 1.8$ & $344 \pm 9$  & $2.5 \pm 1.0$ & 0.03 & 2.9 \\
    62.5 & $35.7 \pm 1.1$ & $35.7 \pm 0.9$ & $316 \pm 6$  & $0.0 \pm 0.7$\tablenotemark{a} & -- & -- \\
    75.0 & $34.5 \pm 1.5$ & $35.5 \pm 1.2$ & $309 \pm 8$  & $-0.5 \pm 1.0$\tablenotemark{a} & -- & -- \\
    \hline
    \multicolumn{7}{c}{H$_2$, $\Delta y=0.05^{\prime\prime}$} \\
    \hline
    25.0  & $-0.8 \pm 0.4$ & $-5.1 \pm 0.3$ & $18.7 \pm 1.5$ & $2.1 \pm 0.2$\tablenotemark{b} & 0.02 & 1.503 \\
    37.5  & $1.3 \pm 0.4$  & $-6.3 \pm 0.3$ & $15.7 \pm 1.6$ & $3.8 \pm 0.3$ & 0.16 & 1.51 \\
    50.0  & $2.3 \pm 0.4$  & $-7.5 \pm 0.4$ & $16.5 \pm 1.7$ & $4.9 \pm 0.3$ & 0.46 & 1.54 \\
    62.5  & $2.1 \pm 0.3$  & $-8.1 \pm 0.4$ & $18.9 \pm 1.6$ & $5.1 \pm 0.2$ & 0.72 & 1.59 \\
    75.0  & $2.0 \pm 0.2$  & $-7.8 \pm 0.4$ & $18.4 \pm 1.4$ & $4.9 \pm 0.2$ & 0.94 & 1.61 \\
    87.5  & $2.4 \pm 0.3$  & $-7.3 \pm 0.4$ & $15.3 \pm 1.6$ & $4.9 \pm 0.3$ & 1.27 & 1.60 \\
    100.0 & $2.3 \pm 0.4$  & $-6.3 \pm 0.5$ & $12.8 \pm 1.9$ & $4.3 \pm 0.3$ & 1.36 & 1.58 \\
    \hline
    \multicolumn{7}{c}{H$_2$, $\Delta y=0.10^{\prime\prime}$} \\
    \hline
    25.0  & $-3.7 \pm 0.2$ & $-6.1 \pm 0.5$ & $13.8 \pm 0.8$ & $1.2 \pm 0.3$\tablenotemark{b} & 0.01 & 1.501 \\
    37.5  & $-2.1 \pm 0.3$ & $-6.5 \pm 0.4$ & $12.1 \pm 0.8$ & $2.2 \pm 0.3$ & 0.05 & 1.503 \\
    50.0  & $-1.0 \pm 0.2$ & $-7.4 \pm 0.3$ & $11.7 \pm 0.5$ & $3.3 \pm 0.2$ & 0.21 & 1.51 \\
    62.5  & $0.1 \pm 0.2$  & $-8.2 \pm 0.4$ & $11.3 \pm 0.6$ & $4.2 \pm 0.2$ & 0.53 & 1.52 \\
    75.0  & $0.5 \pm 0.1$  & $-7.6 \pm 0.2$ & $9.9 \pm 0.3$  & $4.1 \pm 0.1$ & 0.73 & 1.53 \\
    87.5  & $1.7 \pm 0.7$  & $-6.7 \pm 0.3$ & $7.0 \pm 1.1$  & $4.3 \pm 0.4$ & 1.08 & 1.52 \\
    100.0 & $1.0 \pm 0.9$  & $-6.3 \pm 0.3$ & $7.5 \pm 1.3$  & $3.7 \pm 0.5$ & 1.05 & 1.52 \\
    \hline
    \end{tabular}

    \tablecomments{The errors quoted on $v_+$, $v_-$, $v_p$, and $v_\phi$ are $1\sigma$ statistical uncertainties from the line-centroid fits and their propagation. For $r_0$ and $\lambda_\phi$, only nominal values are listed. Additional systematic uncertainties arise from the adopted inclination and stellar mass. The inclination uncertainty dominates the error on $v_p$, contributing approximately $38\%$ {for [Fe~{\sc ii}], and $27\%$ and $11\%$ for H$_2$ at $\Delta y=0.05^{\prime\prime}$ and $0.10^{\prime\prime}$, respectively}, whereas its contribution to the error on $v_\phi$ is below $1\%$. Inclination and stellar mass together introduce first-order systematic uncertainties reaching $46\%$ in $r_0$ and $\sim 24\%$ in $\lambda_\phi$ for [Fe~{\sc ii}], and {$13\%$} in $r_0$ and {$\sim 4\%$} in $\lambda_\phi$ for H$_2$.}
    \tablenotetext{a}{Consistent with zero within $2\sigma$ and excluded from the launching analysis.}
    \tablenotetext{b}{Potentially underestimated due to PSF blending and excluded from the launching analysis.}
\end{table*}

\subsection{Systematic Uncertainties from Inclination and Stellar Mass}
\label{app:systematic_uncertainties}

The uncertainties reported in Table~\ref{tab:launching_properties} propagate the statistical errors on the fitted centroid velocities. Here  we estimate, to first order, the additional systematic uncertainties associated with the adopted inclination and stellar mass.

Since $v_p\propto(\cos i_{\rm flow})^{-1}$ and $v_\phi\propto(\sin i_{\rm axis})^{-1}$, we have
\begin{equation}
\frac{\sigma_{v_p}}{v_p} = \tan (i_{\rm flow}) \, \sigma_i,
\qquad
\frac{\sigma_{v_\phi}}{|v_\phi|} = \cot (i_{\rm axis}) \, \sigma_i,
\end{equation}
where $\sigma_i$ is expressed in radians. For [Fe~{\sc ii}], $i_{\rm flow} = i_{\rm axis} = 83.5^\circ$. {For H$_2$, the flow inclinations are $i_{\rm flow} = 80.9^\circ$ and $69.1^\circ$ at
$\Delta y = 0.05^{\prime\prime}$ and $0.10^{\prime\prime}$, respectively, while $i_{\rm axis} = 83.5^\circ$.} We assume $\sigma_{i_{\rm flow}} = \sigma_{i_{\rm axis}} \equiv \sigma_i = 2.5^\circ$. {The resulting contributions to $v_p$ are approximately $38\%$ for [Fe~{\sc ii}], and $27\%$ and $11\%$ for the two H$_2$ cuts, respectively.}

Differentiating Eq.~(\ref{eq:lever_arm}) gives
\begin{equation}
\frac{{\rm d}\lambda_{\phi}}{\lambda_{\phi}} = C(\lambda_{\phi}) \left( \frac{{\rm d}v_p}{v_p} +\frac{{\rm d}v_\phi}{v_\phi} -\frac{{\rm d}M_\star}{M_\star} \right),
\end{equation}
with $C(\lambda_{\phi}) = (2\lambda_{\phi} - 3)/(3\lambda_{\phi} - 3)$. Neglecting the inclination contribution to $v_\phi$ and assuming that $i$ and $M_\star$ are independent, the relative systematic uncertainty on $\lambda_\phi$ is
\begin{equation}
    \frac{\sigma_{\lambda_{\phi}}}{\lambda_{\phi}} \simeq C(\lambda_{\phi}) \sqrt{ q_i^2 + \left(\frac{\sigma_{M_\star}}{M_\star}\right)^2},
\end{equation}
where $q_i=\tan (i_{\rm flow}) \,\sigma_i$.

The launching radius is given by Eq.~(\ref{eq:angular_momentum}). Differentiating and substituting the differential expression for $\lambda_{\phi}$ gives
\begin{equation}
    \frac{\sigma_{r_0}}{r_0} \simeq \sqrt{ \left[2C(\lambda_{\phi}) q_i \right]^2 + \left[\left( 2C(\lambda_{\phi}) - 1 \right) \frac{\sigma_{M_\star}}{M_\star}\right]^2}.
\end{equation}

{Using $q_i=0.38$ for [Fe~{\sc ii}], $q_i=0.27$ and $0.11$ for the H$_2$ cuts at $\Delta y=0.05^{\prime\prime}$ and $0.10^{\prime\prime}$, respectively, and $\sigma_{M_\star}/M_\star = 0.125$, these expressions yield systematic uncertainties of up to $\sim 46\%$ in $r_0$ and $\sim 24\%$ in $\lambda_\phi$ for the [Fe~{\sc ii}] measurements, and $\sim 13\%$ in $r_0$ and $\sim 4\%$ in $\lambda_\phi$ for the H$_2$ measurements.}

\section{Estimate of the Disk Corotation Radius}
\label{app:corotation}

Although no direct measurement of the stellar rotation period is available for Th~28, an approximate corotation radius can be inferred from its spectroscopic stellar parameters. \citet{Frasca+2017} measured a projected rotational velocity $v\sin i_\star = 41.0 \pm 2.8~{\rm km~s^{-1}}$ and a surface gravity $\log g = 4.10 \pm 0.50$ from VLT/X-shooter spectra of Th~28. Combining the latter with the dynamical stellar mass adopted in this work, $M_\star = 1.6 \pm 0.2 ~ M_\odot$, gives
\begin{equation}
R_\star = \left(\frac{G M_\star}{g}\right)^{1/2} \simeq 1.87 ~ R_\odot.
\end{equation}
Propagating the uncertainties in $M_\star$ and $\log g$ gives $R_\star = 1.87^{+1.46}_{-0.82} ~ R_\odot$ at the $1\sigma$ level. Despite this large formal uncertainty, the nominal value agrees well with $R_\star \simeq 1.96 ~ R_\odot$ adopted by \citet{Murphy+2026}, derived independently from $L_\star = 2.0~L_\odot$ and $T_{\rm eff} = 4900$~K.

To estimate the stellar rotation period, we assume that the stellar rotation axis is aligned with the disk and outflow axis and adopt $i_\star = i_{\rm axis} = 83.5^\circ \pm 2.5^\circ$. The period then follows from
\begin{equation}
P_\star = \frac{2\pi R_\star \sin i_\star}{v\sin i_\star},
\end{equation}
yielding a nominal value of $P_\star \simeq 2.29~{\rm d}.$
The result is only weakly sensitive to the adopted inclination because the system is observed close to edge-on ($\sin i_\star \simeq 1$). Including the uncertainties above gives $P_\star = 2.29^{+1.81}_{-1.01}$~d. 

Combining the relations above, the corotation radius can be written as
\begin{equation}
R_{\rm co} = \left( \frac{G M_\star P_\star^2}{4\pi^2} \right)^{1/3} = \left[ \frac{(G M_\star)^2 \sin^2 i_\star}{g\,(v\sin i_\star)^2} \right]^{1/3},
\end{equation}
which gives $R_{\rm co} = 0.040^{+0.019}_{-0.013}$~au.

This estimate should be regarded as indicative. Th~28 is viewed through a nearly edge-on disk, which strongly suppresses the direct stellar emission, and the observed photospheric spectrum is affected by substantial veiling and likely contains a scattered-light contribution. For this reason, both the interpretation of $v\sin i_\star$ and the spectroscopic surface gravity may be affected by systematic uncertainties not captured by the formal errors above. Nevertheless, the independent estimates of $R_\star$ give consistent values, and the calculation places $R_{\rm co}$ robustly at a characteristic scale of a few $\times 10^{-2}$~au.

\section{Mass-loss rate of the molecular wind}
\label{app:h2_mass_loss}

{We integrated the H$_2$ 1--0 S(1) moment-0 map over the western lobe between projected distances of $0.05^{\prime\prime}$ and $0.15^{\prime\prime}$ along the jet axis and within $\pm 0.25^{\prime\prime}$ transverse to it. The measured line flux is $F_{\rm S(1)} = 2.11 \times 10^{-15}\,\mathrm{erg\,s^{-1}\,cm^{-2}}$.}

{Assuming optically thin emission in LTE, the mass of hot H$_2$ within the aperture is
\begin{equation}
    M_{\rm H_2,hot} = \frac{4\pi d^2 F_{\rm S(1)}\,m_{\rm H_2}}{A_{ul}h\nu f_u(T)} \, 10^{0.4A_{2.12}} \simeq 2.6 \times 10^{-9} \, 10^{0.4A_{2.12}} \, M_\odot,
\end{equation}
where $d=160$~pc, $m_{\rm H_2}$ is the mass of an H$_2$ molecule, $\nu$ is the line frequency, $A_{ul} = 3.47 \times 10^{-7}\, \rm{s^{-1}}$, and $A_{2.12}$ is the extinction at $2.12 \, \mu$m in magnitudes. We adopt an excitation temperature of $2000$~K, which yields an LTE population fraction in the upper level $(v,J)=(1,3)$ of $f_u \simeq 0.0128$.}

{The aperture spans $16$~au along the projected jet axis. Using $15\,\mathrm{km\,s^{-1}}$ as a representative speed along this direction, we estimate a crossing time of $t_{\rm cross}\simeq5.1$~yr. For a steady flow, this gives
\begin{equation}
    \dot M_{\rm H_2,hot} \simeq \frac{M_{\rm H_2,hot}}{t_{\rm cross}} \simeq 5.2\times10^{-10}\,10^{0.4A_{2.12}}\, M_\odot\,\mathrm{yr^{-1}}.
\end{equation}
For $A_{2.12} = 0$ and a stellar accretion rate of $\dot M_{\rm acc} = 2.11\times10^{-7}\,M_\odot\,\mathrm{yr^{-1}}$ \citep{Murphy+2026}, we find $\dot M_{\rm H_2,hot}/\dot M_{\rm acc} \approx 0.25\%$. This order-of-magnitude estimate depends on the adopted excitation temperature, extinction, and crossing time, and applies only to the hot H$_2$ traced by the 1--0 S(1) line in the western lobe.}

\bibliography{TH1528_ERIS}
\bibliographystyle{aasjournalv7.1}

\end{document}